\documentclass[journal]{IEEEtran}
\usepackage{amsmath,amssymb,amsthm}
\usepackage{mathtools}
\usepackage{breqn}
\allowdisplaybreaks
\usepackage{cite}
\usepackage{graphicx}
\usepackage{subcaption}
\usepackage[table]{xcolor}
\usepackage{array}
\usepackage{tabularx}
\usepackage{multirow}
\usepackage{booktabs}
\usepackage{algorithm}
\usepackage{algpseudocode}
\usepackage{comment}
\usepackage{etoolbox}

\newlength{\HeadingAbove}
\newlength{\HeadingBelow}
\makeatletter
\renewcommand{\section}{%
    \@startsection{section}{1}{\z@}%
    {\HeadingAbove}{\HeadingBelow}%
    {\normalfont\normalsize\centering\scshape}}

\renewcommand{\subsection}{%
    \@startsection{subsection}{2}{\z@}%
    {\HeadingAbove}{\HeadingBelow}%
    {\normalfont\normalsize\itshape}}

\renewcommand{\subsubsection}{%
    \@startsection{subsubsection}{3}{\parindent}%
    {\HeadingAbove}{0pt}%
    {\normalfont\normalsize\itshape}}
\makeatother

\usepackage[hidelinks]{hyperref}
\usepackage{cleveref}

\begin{document}
\bstctlcite{IEEEexample:BSTcontrol}
\title{\LARGE AoI-Aware Joint Scheduling and Reconfiguration in Pinching-Antenna Uplinks via Hybrid-Action DRL
}
\author{Muhammad Abu Baker,  
        Boqun Zhao, Weibin Hou, Xinyue Zhang, and Xingqi Zhang
    
    \thanks{M.~A.~Baker is MITACS Graduate Research Intern with the Department of Electrical and Computer Engineering, University of Alberta, Edmonton, AB T6G 2R3, Canada (email: mabubake@ualberta.ca).}%
    \thanks{Boqun Zhao and Xingqi Zhang are with the Department of Electrical and Computer Engineering, University of Alberta, Edmonton, AB T6G 2R3, Canada (e-mail:\{boqun1, xingqi.zhang\}@ualberta.ca).}%
    \thanks{Weibin Hou is with China Academy of Information and Communications Technology, Beijing 100191, China (e-mail: houweibin@caict.ac.cn).}
    \thanks{Xinyue Zhang is with the School of Electrical and Electronic Engineering, University College Dublin, Dublin, D04 V1W8 Ireland (e-mail: xinyue.zhang@ucd.ie).}
}

\maketitle
\begin{abstract}
In this letter, a mobile Internet of Things uplink assisted by a pinching-antenna system (PASS) is studied. Device scheduling and antenna repositioning are jointly optimized to minimize the long-term weighted age of information (AoI). Stochastic arrivals, packet replacement, and finite reconfiguration time are considered under individual average transmission-energy budgets. Under deterministic delivery, analytical minimum-power allocation reduces the learned action to scheduling and antenna displacement. A constrained Markov decision process is formulated, and a multi-pass deep Q-network is adapted to incorporate schedule-specific displacements, feasible position projection, and device-specific energy penalties. Numerical results show that the proposed scheme achieves lower AoI than Fixed-PASS and the conventional-antenna benchmark, while enabling priority-dependent freshness allocation.

\end{abstract}
\vspace{-5pt}
\section{Introduction}
Freshness management in Internet of Things (IoT) uplink communication involves joint scheduling in terms of channel-specific transmission costs and the energy available for devices~\cite{P6}. The use of deep reinforcement learning (DRL) methods to solve such joint problems in view of stochastic arrivals of packets and age of information (AoI) as freshness measure becomes evident~\cite{P10}. Pinching-antenna systems (PASS) employ spatiotemporal management by changing pinching-antenna (PA) positions in dielectric waveguides which affects not only the distance but also phase relations in the process of beamforming~\cite{P7,P8}. The finite speed of change of the PA position means that there is a loss in time due to shorter transmission period and, possibly, higher energy costs needed to transmit a certain amount of data. The joint problem thus arises of managing AoI and transmission time-energy trade-offs.

The existing works on PASS consider the problem of sum-rate maximization in the uplink and joint optimization of antennas and power allocation~\cite{A1} and minimization of transmit power with users' rate constraints~\cite{P8}. Hu \emph{et al.}~\cite{A2} study the average AoI for the PA-assisted wireless-powered network in the presence of probabilistic blockage. In addition, Wang \emph{et al.}~\cite{A3} consider joint optimization of device selection and PA placement with finite-speed reconfiguration for federated learning, where reconfiguration of the PA is carried out while the devices perform local training. None of the above-mentioned works takes into account the problem of scheduling along with the reconfiguration of PA in the case of stochastic packet arrivals and packet replacement under individual device energy budgets. The freshness gain due to packet delivery depends both on receiver AoI and buffered packet age.

\begin{figure}[t]
    \centering
    \includegraphics[width=\columnwidth]{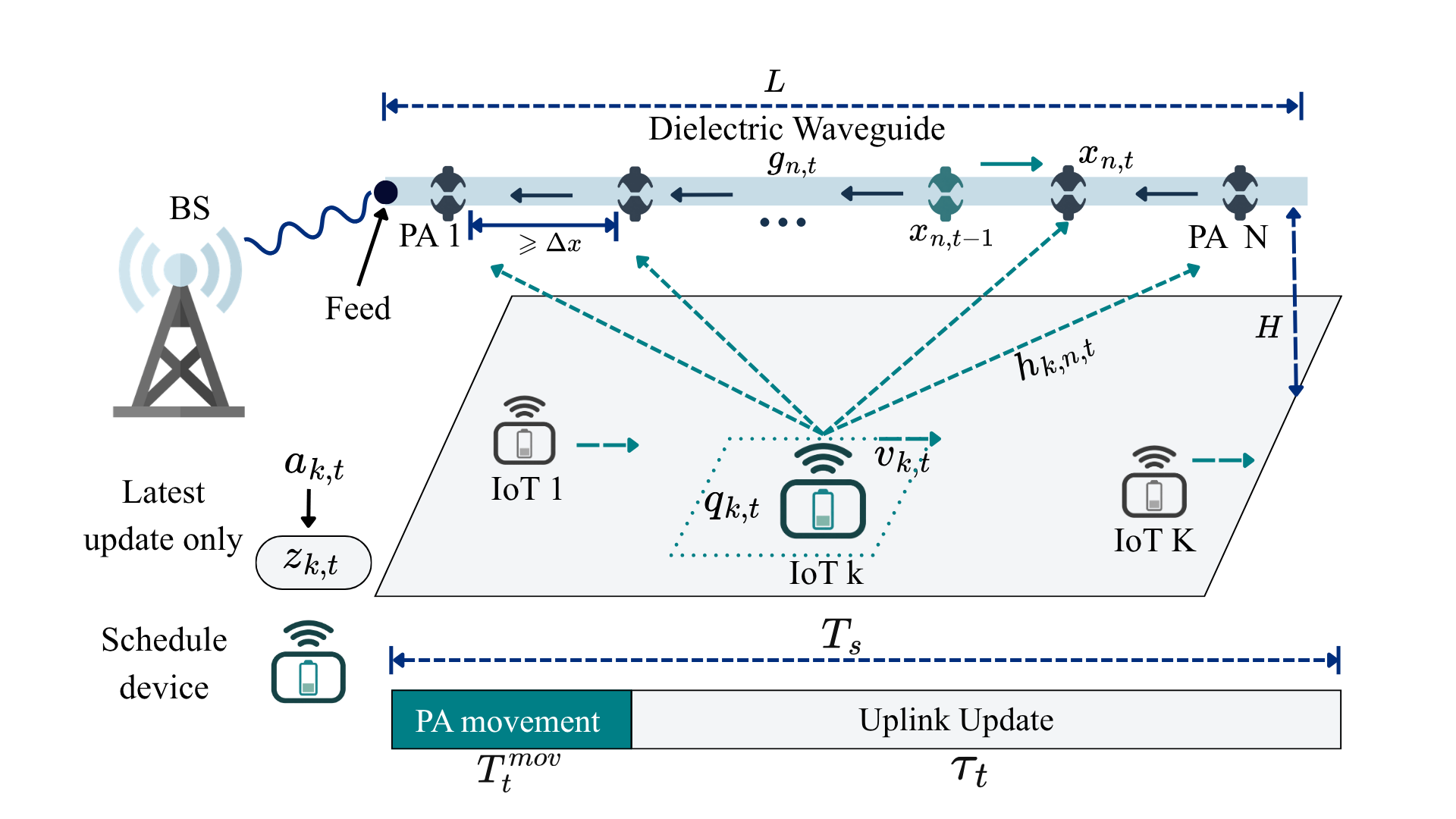}
    \caption{PASS-assisted mobile IoT uplink system.}
    \label{fig:system_model}
    \vspace{-5pt}
\end{figure}

In this letter, we exploit the PASS reconfiguration to jointly optimize time-division multiple access (TDMA) scheduling and PA positioning for long-term weighted AoI minimization under individual average transmission-energy budgets~\cite{C4}. Analytical minimum-power allocation reduces the learned action to device selection and PA displacement. We formulate a constrained Markov decision process (CMDP) and adapt a multi-pass deep Q-network (MP-DQN) with scheduling masks, feasible PA projection, and device-specific energy penalties. Comparisons include proximal policy optimization (PPO), soft actor–critic (SAC)~\cite{C7}, Fixed-PASS, Greedy, Random, and a conventional uniform linear array (ULA) with maximal-ratio combining (MRC) and random selection among buffered devices. Evaluations characterize the freshness–energy tradeoff and priority differentiation across traffic loads and PA counts.

\begin{itemize}  
   \item We formulate joint device scheduling and PA reconfiguration for PASS-assisted mobile IoT uplinks to minimize long-term weighted AoI under individual energy budgets, accounting for stochastic arrivals, packet replacement, and finite repositioning time.

\item We exploit analytical transmit-power allocation to reduce the learned action to scheduling and PA displacement. A CMDP-based controller adapts MP-DQN with feasible position projection and device-specific energy penalties.

\item Numerical comparisons with learning and non-learning benchmarks demonstrate AoI gains and quantify the effects of PA count, traffic load, energy budgets, and priority weights on network and individual freshness.
\end{itemize}

\section{System Model and Problem Formulation}\label{sec:2}
\subsection{System Model}
We consider a PASS in which a base station (BS) collects uplink status updates from $K$ mobile, single-antenna IoT devices, as shown in Fig.~\ref{fig:system_model}. The BS is connected to a dielectric waveguide of length $L$, deployed parallel to the $x$-axis at height $H$ and equipped with $N$ movable PAs. The device and PA index sets are denoted by $\mathcal{K}=\{1,\ldots,K\}$ and $\mathcal{N}=\{1,\ldots,N\}$, respectively. Time is divided into slots of duration $T_s$. The waveguide feed point is located at $\boldsymbol{\psi}_0^{\mathrm{P}}=[x_0,0,H]^{\mathsf{T}}$, while the position of PA $n$ in slot $t$ is $\boldsymbol{\psi}_{n,t}^{\mathrm{P}}=[x_{n,t},0,H]^{\mathsf{T}}$. The PA configuration is denoted by $\mathbf{x}_t=[x_{1,t},\ldots,x_{N,t}]^{\mathsf{T}}$. Device $k$ is located at $\mathbf{q}_{k,t}=[q_{k,t}^{x},q_{k,t}^{y},0]^{\mathsf{T}}$ at the beginning of slot $t$. Device $k$ moves within a prescribed rectangular region $\mathcal{R}_k$ on the ground plane with velocity $\mathbf{v}_{k,t}=[v_{k,t}^{x},v_{k,t}^{y}]^{\mathsf{T}}$ and constant speed $\|\mathbf{v}_{k,t}\|_2=v_k^{\max}$. Upon reaching a boundary, the velocity component normal to that boundary reverses.

\subsubsection{Channel and PA Reconfiguration}The free-space channel from device $k$ to PA $n$ is expressed as \cite{C1}
\begin{equation}
    h_{k,n,t}=\frac{\sqrt{\rho_0}}{d_{k,n,t}}
    e^{-j\frac{2\pi}{\lambda}d_{k,n,t}},
    \label{eq:free_space_channel}
\end{equation}
where $d_{k,n,t}=\|\mathbf{q}_{k,t}-\boldsymbol{\psi}_{n,t}^{\mathrm{P}}\|_2$ is their distance, $\rho_0=(\lambda/4\pi)^2$, and $\lambda=c/f_c$. Here, $c$ is the speed of light and $f_c$ is the carrier frequency. The corresponding channel vector is $\mathbf{h}_{k,t}=[h_{k,1,t},\ldots,h_{k,N,t}]^{\mathsf{T}}$. Neglecting in-waveguide attenuation, the response from PA $n$ to the feed point is $g_{n,t}=e^{-j\frac{2\pi}{\lambda_g}\ell_{n,t}},$ where $\ell_{n,t}=|x_{n,t}-x_0|$ is the propagation distance inside the waveguide and $\lambda_g=\lambda/n_{\mathrm{eff}}$ is the guided wavelength \cite{C2}. The parameter $n_{\mathrm{eff}}$ denotes the waveguide's effective refractive index. Defining $\mathbf{g}_t=[g_{1,t},\ldots,g_{N,t}]^{\mathsf{T}}$, the composite uplink channel under the ideal coherent-sum model is $\mathbf{h}_{k,t}^{\mathsf{T}}\mathbf{g}_t$.

When device $k$ transmits with power $p_{k,t}$, the received signal-to-noise ratio (SNR) at the BS is
\begin{equation}
    \gamma_{k,t}
    =\frac{p_{k,t}\left|\mathbf{h}_{k,t}^{\mathsf{T}}\mathbf{g}_t\right|^2}
    {N\sigma^2}
    =p_{k,t}\zeta_{k,t},
    \label{eq:uplink_snr}
\end{equation}
where $\zeta_{k,t}=|\mathbf{h}_{k,t}^{\mathsf{T}}\mathbf{g}_t|^2/(N\sigma^2)$ denotes the channel quality per unit transmit power. Here, $N\sigma^2$ is the aggregate noise power under the assumption of independent, equal-variance noise contributions of variance $\sigma^2$ from the $N$ PAs \cite{C3}. The PAs remain within the waveguide and maintain a minimum separation $\Delta x$ between adjacent elements. Each PA can move by at most $\alpha_{\mathrm{PA}}v_{\mathrm{PA}}T_s$ per slot, where $v_{\mathrm{PA}}$ is the actuator speed and $\alpha_{\mathrm{PA}}\in(0,1]$ limits the permitted displacement. Since all PAs reposition simultaneously before data transmission, the reconfiguration time is
\begin{equation}
    T_t^{\mathrm{mov}}
    =\frac{\max_{n\in\mathcal{N}}
    |x_{n,t}-x_{n,t-1}|}{v_{\mathrm{PA}}}.
    \label{eq:pa_reconfiguration_time}
\end{equation}

\subsubsection{Uplink Transmission} The devices access the uplink through TDMA, with at most one device scheduled per slot. Let $u_{k,t}\in\{0,1\}$ indicate whether device $k$ is scheduled in slot $t$. For a scheduled device, the achievable rate is
\begin{equation}
    R_{k,t}=B\log_2(1+\gamma_{k,t}),
    \label{eq:achievable_rate}
\end{equation}
where $B$ is the bandwidth and $D_k$ is the update size in
bits. The remaining transmission time is
$\tau_t=T_s-T_t^{\mathrm{mov}}\geq(1-\alpha_{\mathrm{PA}})T_s$.
Setting $R_{k,t}=D_k/\tau_t$ yields the minimum required
transmit power
\begin{equation}
    p_{k,t}^{\mathrm{req}}
    =\frac{2^{D_k/(B\tau_t)}-1}{\zeta_{k,t}},
    \label{eq:required_transmit_power}
\end{equation}
for $\tau_t>0$ and $\zeta_{k,t}>0$; otherwise, $p_{k,t}^{\mathrm{req}}=\infty$. Thus, the required power is determined analytically once the device and PA configuration are selected.

\subsubsection{Update Arrivals and Buffer Model} At the beginning of slot $t$, device $k$ generates an update through
\begin{equation}
    a_{k,t}\sim\mathrm{Bernoulli}(\lambda_k),
    \label{eq:packet_arrival}
\end{equation}
which occurs independently of both time and other devices. Each device maintains a single-packet buffer, where a new update replaces any stored packet. We denote the post-arrival occupancy and packet age by \(b_{k,t}\in\{0,1\}\) and \(z_{k,t}\ge0\), respectively. A new arrival sets \((b_{k,t},z_{k,t})=(1,0)\), and an empty buffer has \(z_{k,t}=0\). Under deterministic delivery, a scheduled buffered update succeeds when its required power does not exceed \(P_k^{\max}\). The delivery indicator is
\begin{equation}
    d_{k,t}
    =u_{k,t}b_{k,t}\,
    \mathbf{1}\!\left\{
    p_{k,t}^{\mathrm{req}}\le P_k^{\max}
    \right\},
    \label{eq:successful_delivery}
\end{equation}
where $\mathbf{1}\{\cdot\}$ denotes the indicator function. Accordingly, the actual transmit power is
\begin{equation}
    p_{k,t}
    =
    \begin{cases}
        p_{k,t}^{\mathrm{req}}, & d_{k,t}=1,\\[2pt]
        0, & d_{k,t}=0.
    \end{cases}
    \label{eq:actual_transmit_power}
\end{equation}
Thus, an infeasible selection with $p_{k,t}^{\mathrm{req}}>P_k^{\max}$ results in no transmission and no delivery. After transmission, the buffer occupancy is \(b_{k,t}^{+}=b_{k,t}(1-d_{k,t})\). Processing the next arrival gives
\begin{equation}
    b_{k,t+1}
    =a_{k,t+1}
    +(1-a_{k,t+1})b_{k,t}^{+}.
    \label{eq:buffer_evolution}
\end{equation}
The age of the buffered packet evolves as
\begin{equation}
    z_{k,t+1}
    =
    \begin{cases}
        0,
        & a_{k,t+1}=1,\\[2pt]
        z_{k,t}+1,
        & a_{k,t+1}=0,\ b_{k,t}^{+}=1,\\[2pt]
        0,
        & a_{k,t+1}=0,\ b_{k,t}^{+}=0.
    \end{cases}
    \label{eq:buffered_packet_age}
\end{equation}

\subsubsection{Weighted AoI} Let $A_{k,t}$ denote the AoI at the BS at the start of slot $t$,
measured in slots since the generation of the freshest update
received from device $k$ \cite{C6}. Its evolution is
\begin{equation}
    A_{k,t+1}
    =
    \begin{cases}
        z_{k,t}+1, & d_{k,t}=1,\\[2pt]
        A_{k,t}+1, & d_{k,t}=0.
    \end{cases}
    \label{eq:aoi_evolution}
\end{equation}
A successful delivery resets the AoI to the packet age plus one slot; otherwise, it increases by one. To capture different device priorities, let $\omega_k>0$ denote the weight assigned to device $k$, with $\sum_{k=1}^{K}\omega_k=1$. The weighted network AoI is
\begin{equation}
    A_t^{\mathrm{w}}
    =\sum_{k=1}^{K}\omega_k A_{k,t}.
    \label{eq:weighted_network_aoi}
\end{equation}
Device \(k\) consumes transmission energy \(E_{k,t}^{\mathrm{tx}}=p_{k,t}\tau_t\) in slot \(t\). We denote its average transmission-energy budget per slot by \(\bar E_k\). Scheduling and PA positioning determine this expenditure through the available airtime and required transmit power.

\subsection{Problem Formulation}
To minimize the long-term weighted average AoI, a causal policy \(\pi\in\Pi\) selects the device schedule \(\{u_{k,t}\}_{k\in\mathcal K}\) and PA configuration \(\mathbf x_t\) at the beginning of each slot \(t\), based on the available system information~\cite{C5}. We formulate the problem as follows:
\begin{equation}
\begin{aligned}
(\mathrm{P1})\quad
\min_{\pi\in\Pi}\quad
& \limsup_{T\to\infty}\frac{1}{T}
  \sum_{t=1}^{T}
  \mathbb{E}_{\pi}\!\left[A_t^{\mathrm{w}}\right]
\\
\mathrm{s.t.}\quad
& \mathrm{C}_1:\ \sum_{k=1}^{K}u_{k,t}\le1,
\\
& \mathrm{C}_2:\ u_{k,t}\in\{0,1\},\
  u_{k,t}\le b_{k,t},
\\
& \mathrm{C}_3:\ 0\le p_{k,t}\le u_{k,t}P_k^{\max},
\\
& \mathrm{C}_4:\ 0\le x_{n,t}\le L,
\\
& \mathrm{C}_5:\ x_{n,t}-x_{n-1,t}\ge\Delta x,
\\
& \mathrm{C}_6:\ |x_{n,t}-x_{n,t-1}|
  \le\alpha_{\mathrm{PA}}v_{\mathrm{PA}}T_s,
\\
& \mathrm{C}_7:\ \limsup_{T\to\infty}\frac{1}{T}
  \sum_{t=1}^{T}
  \mathbb{E}_{\pi}\!\left[E_{k,t}^{\mathrm{tx}}\right]
  \le\bar{E}_k.
\end{aligned}
\label{eq:problem_formulation}
\end{equation}
Constraints apply for all relevant $k\in\mathcal{K}$,
$n\in\mathcal{N}$, and slots $t$, with
$n=2,\ldots,N$ in $\mathrm{C}_5$.
Here, $\mathbb{E}_{\pi}[\cdot]$ denotes expectation under $\pi$. Required and actual transmit powers follow (\ref{eq:required_transmit_power}) and (\ref{eq:actual_transmit_power}), respectively. Constraints $\mathrm{C}_1$--$\mathrm{C}_3$ enforce TDMA access, buffer availability, and peak-power limits; $\mathrm{C}_4$--$\mathrm{C}_6$ impose PA positioning and movement limits; and $\mathrm{C}_7$ enforces the average energy budgets. The temporal coupling of PA movement and AoI motivates a CMDP formulation.

\section{Learning-Based Scheduling and Reconfiguration}
To address $(\mathrm{P1})$, we formulate joint scheduling and PA reconfiguration as a CMDP. An MP-DQN learns the hybrid control policy. Lagrangian penalties incorporate the per-device average energy constraints.

\subsection{CMDP Formulation}
\subsubsection{State} At the beginning of slot $t$, after processing packet arrivals and before PA repositioning, the system state is
\begin{equation}
\begin{aligned}
s_t=\big[&
\mathbf{A}_t^{\mathsf{T}},
\mathbf{b}_t^{\mathsf{T}},
\mathbf{z}_t^{\mathsf{T}},
\mathbf{x}_{t-1}^{\mathsf{T}},
\bar{\boldsymbol{\zeta}}_t^{\mathsf{T}},
(\mathbf{q}_t^{xy})^{\mathsf{T}},
(\mathbf{v}_t^{xy})^{\mathsf{T}}
\big]^{\mathsf{T}}.
\end{aligned}
\label{eq:cmdp_state}
\end{equation}
Here, $\mathbf{A}_t,\mathbf{b}_t,\mathbf{z}_t$ collect the per-device AoI, buffer occupancies, and packet ages, respectively. The vectors $\mathbf{q}_t^{xy},\mathbf{v}_t^{xy}\in\mathbb{R}^{2K}$ collect ground-plane positions and velocities, giving a state dimension of $8K+N$. The derived channel-quality vector $\bar{\boldsymbol{\zeta}}_t$ is evaluated using $\mathbf{q}_t^{xy}$ and $\mathbf{x}_{t-1}$. The networks receive the observation $o_t=f_{\mathrm{obs}}(s_t)$, where $f_{\mathrm{obs}}$ normalizes the features and caps the AoI and packet-age components.
\subsubsection{Hybrid Action} The controller selects a hybrid action
\begin{equation}
    a_t=(k_t,\tilde{\boldsymbol{\delta}}_t),
    \qquad
    \tilde{\boldsymbol{\delta}}_t\in[-1,1]^N,
    \label{eq:hybrid_action}
\end{equation}
where $k_t\in\{0\}\cup\{k\in\mathcal{K}:b_{k,t}=1\}$ identifies the scheduled device, with $k_t=0$ denoting idling. Accordingly, $u_{k,t}=\mathbf{1}\{k_t=k\}$. The vector $\tilde{\boldsymbol{\delta}}_t$ specifies the normalized PA displacements, yielding $
    \mathbf{x}_t=
    \operatorname{Proj}_{\mathcal{X}_t}\!
    \left(
    \mathbf{x}_{t-1}
    +\alpha_{\mathrm{PA}}v_{\mathrm{PA}}T_s
    \tilde{\boldsymbol{\delta}}_t
    \right),$ where $\operatorname{Proj}_{\mathcal{X}_t}$ denotes Euclidean projection onto the set satisfying the waveguide, minimum-spacing, and displacement constraints in $(\mathrm{P1})$. An idle action may still reposition the PAs without transmitting an update.

\subsubsection{Transitions}
The next state is $s_{t+1}=F(s_t,a_t,\mathbf{a}_{t+1}),$ where $F$ applies the delivery, buffer, AoI, and mobility updates defined above, and $\mathbf{a}_{t+1}=[a_{1,t+1},\ldots,a_{K,t+1}]^{\mathsf{T}}$ collects the next-slot Bernoulli arrivals. Channel-quality features are recomputed using the updated device positions and PA configuration $\mathbf{x}_t$.

\subsubsection{AoI Reward and Lagrangian Energy Cost}We penalize the next-slot weighted AoI through \(r_t^{\mathrm{AoI}}=-A_{t+1}^{\mathrm w}/A_{\mathrm{ref}}\) and normalize each device’s energy cost as \(c_{k,t}=E_{k,t}^{\mathrm{tx}}/\bar E_k\), where \(A_{\mathrm{ref}}>0\). The reward uses uncapped AoI values. The energy constraint in $(\mathrm{P1})$ corresponds to a long-term average normalized cost no greater than one. During training, energy costs enter through the Lagrangian reward
\begin{equation}
    r_t^{\boldsymbol{\mu}}
    =r_t^{\mathrm{AoI}}
    -\sum_{k=1}^{K}\mu_k(c_{k,t}-\beta_E),
    \label{eq:lagrangian_reward}
\end{equation}
where $\mu_k\ge0$ are adaptive multipliers and $\beta_E\in(0,1]$ is the normalized training target. Setting $\beta_E=1$ matches the original budget, while $\beta_E<1$ sets a conservative target. The multipliers are updated using measured average energy costs.

\subsection{Hybrid Policy Optimization}
To incorporate the energy constraints into hybrid policy optimization, we adapt the Lagrange multipliers using measured normalized costs. Let $\bar{c}_k^{(j)}$ denote device $k$'s average normalized cost over dual-update window $j$. The smoothed costs and multipliers are updated as
\begin{equation}
\begin{aligned}
\widehat{c}_k^{(j)}
&=\beta_{\mathrm{EMA}}\widehat{c}_k^{(j-1)}
 +(1-\beta_{\mathrm{EMA}})\bar{c}_k^{(j)},
\\
\mu_k^{(j+1)}
&=\operatorname{clip}_{[0,\mu_{\max}]}\!
\left[
\mu_k^{(j)}
+\eta_\mu\big(\widehat{c}_k^{(j)}-\beta_E\big)
\right],
\end{aligned}
\label{eq:dual_multiplier_update}
\end{equation}
for $k\in\mathcal{K}$, where $\beta_{\mathrm{EMA}}\in[0,1)$ is the smoothing factor, $\eta_\mu>0$ is the multiplier step size, and $\mu_{\max}>0$ is the multiplier cap. The update increases a device's energy penalty when its smoothed cost exceeds the training target $\beta_E$. This common update rule is used in the MP-DQN, PPO, and SAC. 

\begin{figure*}[t!]
    \centering
    \captionsetup{skip=0pt}

    \begin{subfigure}[t]{0.335\textwidth}
        \centering
        \includegraphics[width=\linewidth]{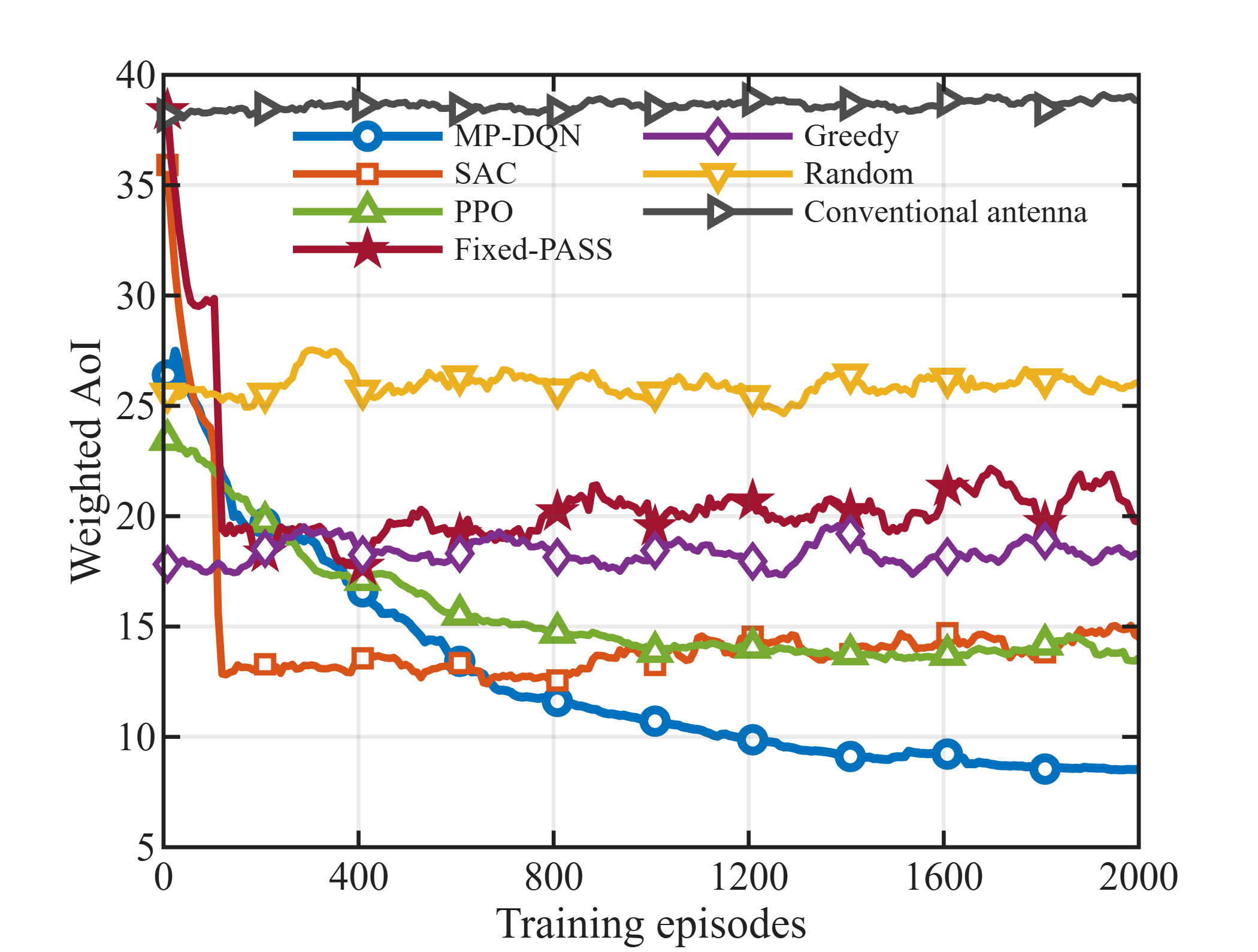}
        \caption{}
        \label{fig:aoi_results}
    \end{subfigure}\hfill%
    \begin{subfigure}[t]{0.30\textwidth}
        \centering
        \includegraphics[width=\linewidth]{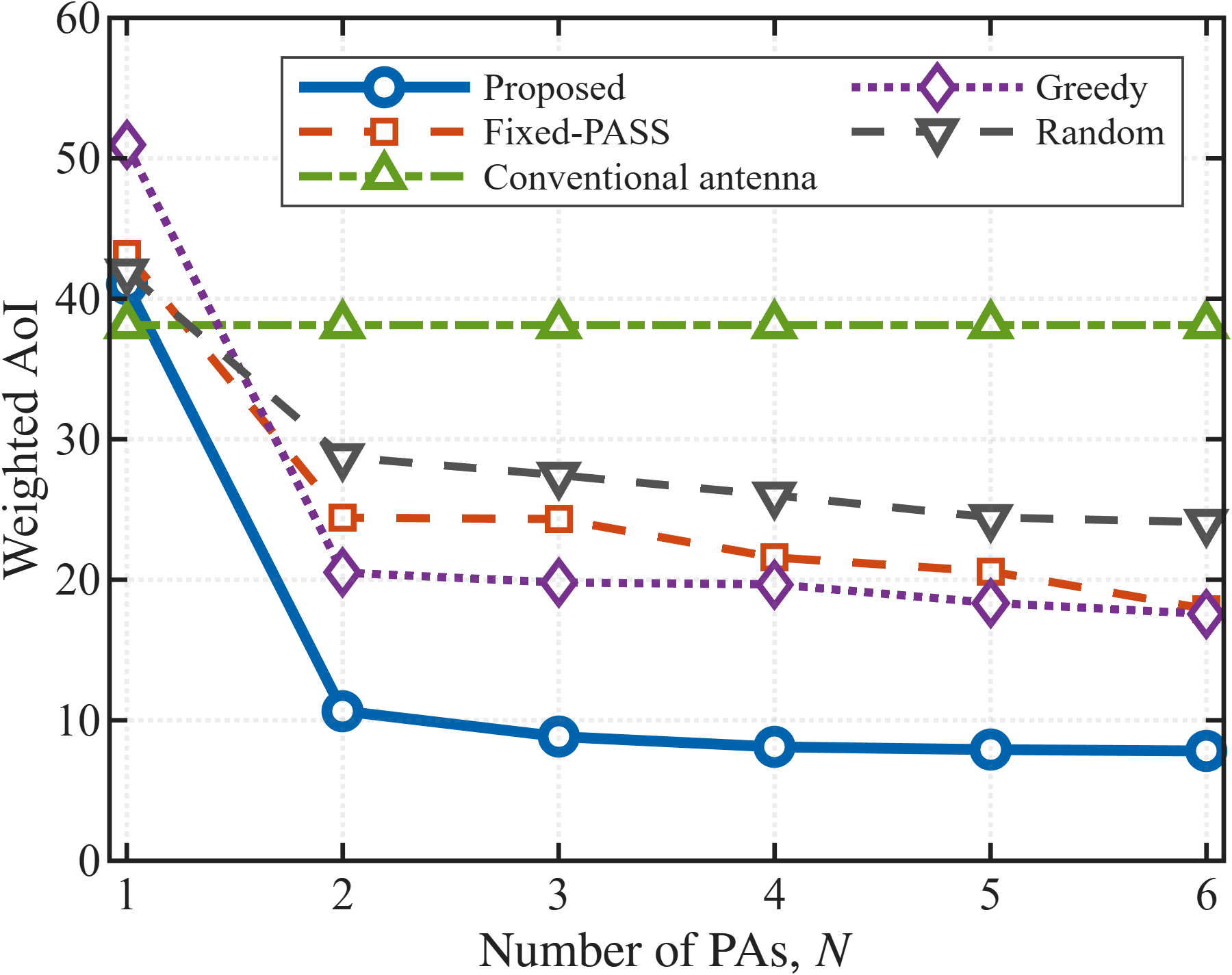}
        \caption{}
        \label{fig:aoi_vs_users}
    \end{subfigure}\hfill%
    \begin{subfigure}[t]{0.316\textwidth}
        \centering
        \includegraphics[width=\linewidth]{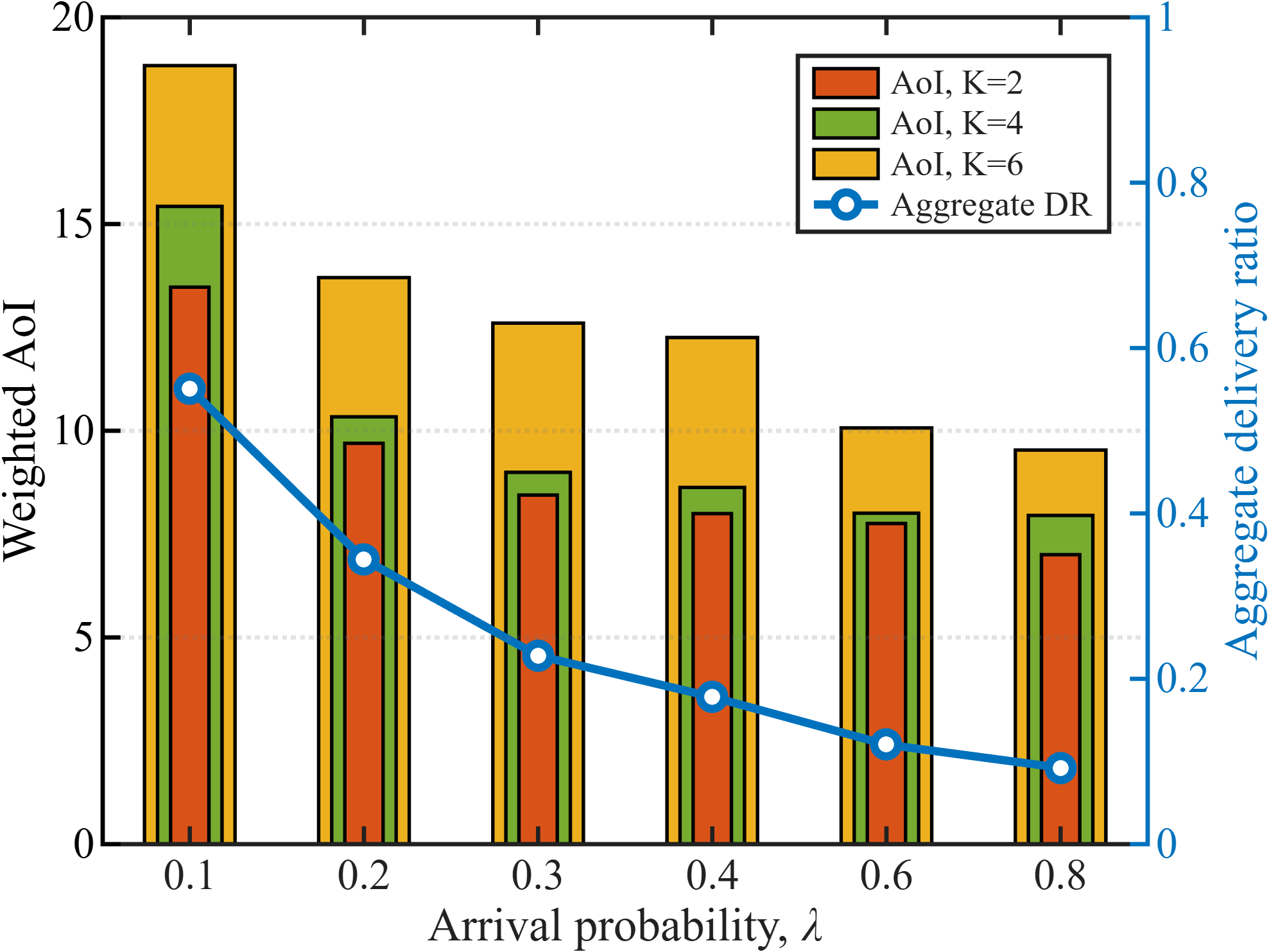}
        \caption{}
        \label{fig:aoi_vs_arrival}
    \end{subfigure}
    \vspace{5pt}
    \caption{AoI performance under different network settings.
    (a) Weighted AoI during training.
    (b) Weighted AoI versus number of PAs.
    (c) Weighted AoI and aggregate delivery ratio versus arrival probability.}
    \label{fig:results}
\end{figure*}
\subsubsection{Multi-Pass DQN}
To reduce AoI under the energy budgets, we coordinate device scheduling and PA movement using MP-DQN \cite{D1}. A parameter network with weights $\theta$ produces a displacement candidate $\boldsymbol{\delta}_{\theta}^{(k)}(o)$ for each schedule; its clipped version is denoted by $\widehat{\boldsymbol{\delta}}_{\theta}^{(k)}(o)\in[-1,1]^N$. A shared critic $Q_{\phi}$ evaluates each schedule in a separate pass, with unrelated parameter blocks zeroed. For $\mathcal{U}_t=\{0\}\cup\{k\in\mathcal{K}:b_{k,t}=1\}$, greedy scheduling follows
\begin{equation}
    k_t=\underset{k\in\mathcal{U}_t}{\arg\max}\;
    Q_{\phi}\!\left(
    o_t,k,\widehat{\boldsymbol{\delta}}_{\theta}^{(k)}(o_t)
    \right).
    \label{eq:mpdqn_greedy_schedule}
\end{equation}
We map the selected displacement \(\tilde{\boldsymbol\delta}_t=\widehat{\boldsymbol\delta}_\theta^{(k_t)}(\mathbf o_t)\) to feasible PA positions through the projection in Section III-A2. Training uses a discounted surrogate of (P1). For replay sample \(i\), let \(k_i^\star\) be the next schedule selected by the online greedy rule. Using the reward in \eqref{eq:lagrangian_reward}, the Double MP-DQN target is
\begin{equation}
\begin{aligned}
    y_i={}&r_i^{\boldsymbol{\mu}}
    +\gamma(1-\chi_i)
    Q_{\bar{\phi}}\!\left(
    o_i',k_i^\star,
    \widehat{\boldsymbol{\delta}}_{\theta}^{(k_i^\star)}(o_i')
    \right).
\end{aligned}
\label{eq:double_mpdqn_target}
\end{equation}
Here, \(\bar\phi\) denotes the target critic weights, \(\gamma\) is the discount factor, and \(\chi_i\) marks episode termination, including the training horizon. The critic minimizes the Huber loss between its stored-action prediction and \(y_i\). We update the parameter network to maximize the mean value over valid schedules:
\begin{equation}
\begin{aligned}
    J_{\delta}(\theta)
    =\mathbb{E}_{i\sim\mathcal{B}}\!\Bigg[
    &\frac{1}{|\mathcal{U}_i|}
    \sum_{k\in\mathcal{U}_i}
    Q_{\phi}\!\left(
    o_i,k,\boldsymbol{\delta}_{\theta}^{(k)}(o_i)
    \right)
    \Bigg],
\end{aligned}
\label{eq:mpdqn_parameter_objective}
\end{equation}
where $\mathcal{B}$ is a replay minibatch. Training uses inverting gradients, soft target updates, and \(\epsilon\)-greedy scheduling with Ornstein–Uhlenbeck displacement noise.

\subsubsection{PPO} Here, a masked categorical scheduler selects the device, while a schedule-conditioned Gaussian policy generates PA displacements bounded by $\tanh(\cdot)$. The clipped policy objective combines the reward advantage with multiplier-weighted per-device cost advantages. We update energy multipliers through \eqref{eq:dual_multiplier_update}, and the previously defined projection enforces PA feasibility.

\subsubsection{SAC} For SAC, we combine a masked categorical scheduler with schedule-conditioned, squashed-Gaussian PA controls. Twin critics learn action values using the reward in \eqref{eq:lagrangian_reward}, while the actor maximizes an entropy-regularized objective averaged over valid schedules. Scheduling and displacement use separate entropy coefficients, and the energy multipliers follow \eqref{eq:dual_multiplier_update}.

\section{Numerical Results}\label{sec:4}
\begin{figure*}[t!]
    \centering
    \captionsetup{skip=0pt} 
    \setlength{\abovecaptionskip}{0pt}
    \setlength{\belowcaptionskip}{0pt}
    \vspace{-11pt}
    \begin{subfigure}{0.32\textwidth}
        \centering
        \includegraphics[width=\linewidth]{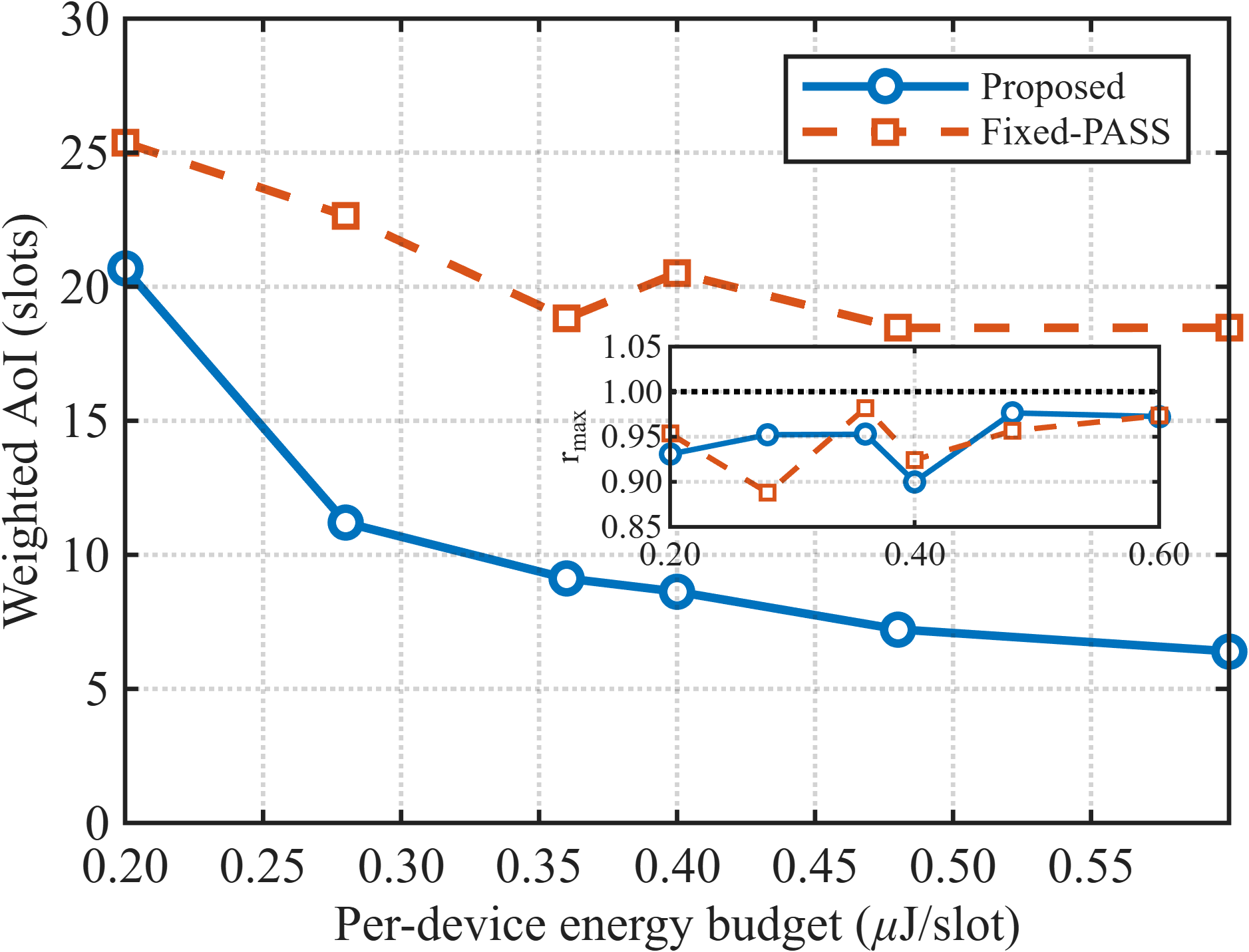}
        \caption{}
        \label{fig:aoi_results}
    \end{subfigure}\hspace{1em}
    \quad
    \begin{subfigure}{0.58\textwidth}
        \centering
        \includegraphics[width=\linewidth]{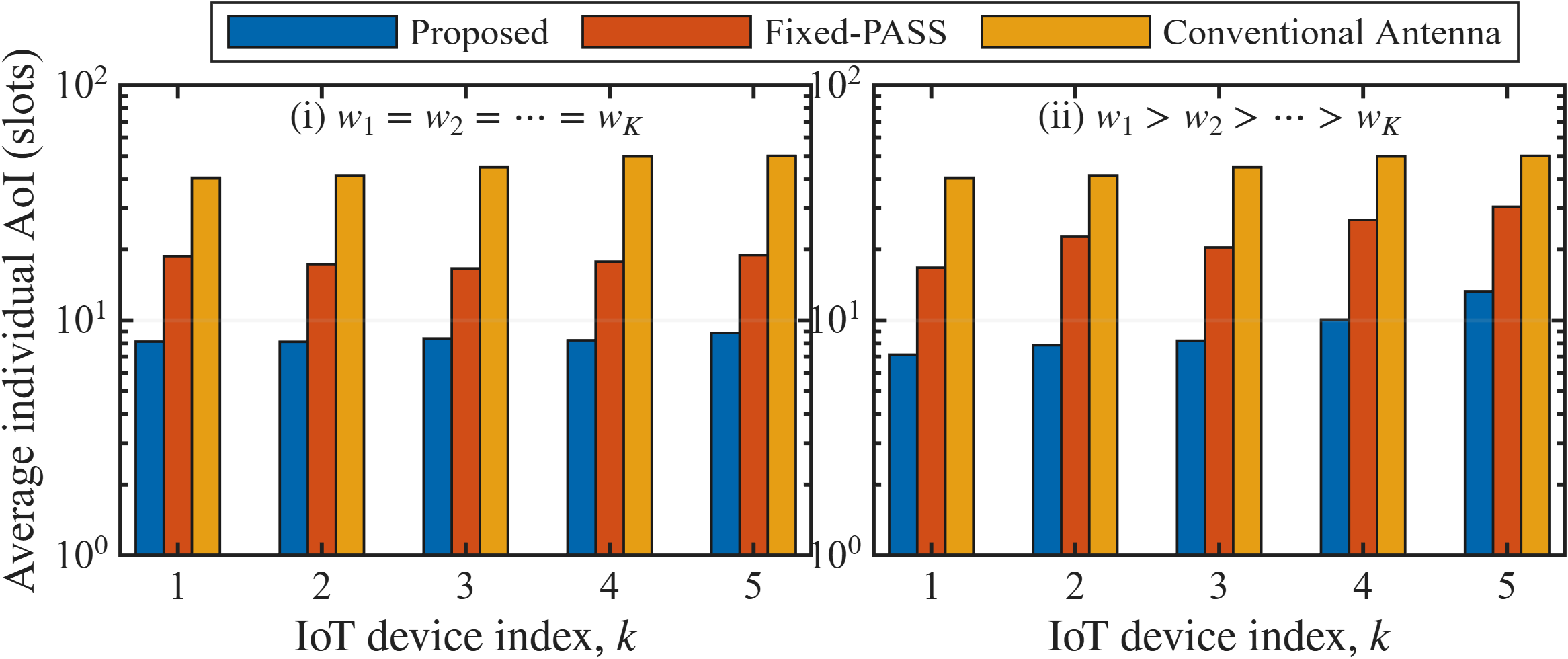}
                        \caption{}
        \label{fig:aoi_vs_users}
    \end{subfigure}
    \vspace{5pt}
\caption{AoI performance under energy budgets and device priorities:
    (a) Weighted AoI versus per-device energy budget; inset: maximum normalized average transmission energy \(r_{\max}\). 
    (b) Per-device AoI under uniform and graded priority weights.}
    \label{fig:all2}
\end{figure*}
Unless otherwise stated, we use $K=N=4$, $L=10\,\mathrm{m}$, and $H=3\,\mathrm{m}$. We set $f_c=28\,\mathrm{GHz}$, $B=200\,\mathrm{kHz}$, $n_{\mathrm{eff}}=1.4$, and $\sigma^2=10^{-12}\,\mathrm{W}$. The slot duration is $T_s=10\,\mathrm{ms}$, with $v_{\mathrm{PA}}=1\,\mathrm{m/s}$, $\alpha_{\mathrm{PA}}=0.2$, and $\Delta x\simeq\lambda/2$. Devices move at speeds up to $0.1\,\mathrm{m/s}$ within $1\,\mathrm{m}\times1\,\mathrm{m}$ regions centered at $(1,1.5)$, $(3.5,-2.5)$, $(6.5,3.5)$, and $(9,-4.5)\,\mathrm{m}$. Each device generates $9000$-bit updates with probability $0.4$ per slot and has $P_k^{\max}=1\,\mathrm{mW}$, $\bar{E}_k=0.4\,\mu\mathrm{J}$ per slot, and $\omega_k=1/K$. Each learning method is trained for $512{,}000$ environment steps using two hidden layers of $256$ neurons and minibatches of $256$ samples. The discount factors are $0.97$ for MP-DQN and $0.99$ for PPO and SAC, with $\beta_E=0.9$. Our method is benchmarked against the following schemes:
\begin{itemize}
    \item \textbf{Fixed-PASS:} We fix the PAs at $x_n=(n-\tfrac{1}{2})L/N$, giving $[1.25,3.75,6.25,8.75]\,\mathrm{m}$ for $N=4$, no repositioning overhead, so $\tau_t=T_s$. And scheduling is done by DRL.

    \item \textbf{Greedy:} We select the buffered device with the largest score \(\omega_k(A_{k,t}-z_{k,t})\), idling when all buffers are empty. We independently draw normalized PA displacements from \(\mathcal U[-1,1]\) and project the resulting positions onto the feasible set.

    \item \textbf{Random:} The scheduling action is drawn uniformly from $\mathcal{U}_t$. PA displacement is done using the same procedure as Greedy.

    \item \textbf{Conventional Antenna:} A fixed $M$-element ULA with $\lambda/2$ spacing, centered at $(0,0,H)$, uses MRC reception. We select uniformly among buffered devices and use \(\tau_t=T_s\).
\end{itemize}
In Fig.~\ref{fig:results}(a), SAC reduces AoI faster initially, but MP-DQN reaches the lowest final weighted AoI of about \(8.5\) slots, versus \(13.5\) for PPO and \(15\) for SAC. MP-DQN evaluates each scheduling choice with its own PA-displacement candidate, allowing device selection to account for channel gain and airtime lost to movement. Fixed-PASS remains near \(20\) slots with fixed PA positions, while Greedy and Random incur higher AoI with movements chosen independently of the scheduled device. The conventional array yields approximately \(39\) slots with fixed geometry and random selection among buffered devices. In the PA-count sweep with \(K=4\), increasing \(N\) from 1 to 2 reduces proposed MP-DQN’s AoI from \(41.03\) to \(10.66\) slots, approximately \(74\%\), as shown in Fig.~\ref{fig:results}(b). This reduction is consistent with improved spatial coverage and peak-power feasibility. Further gains diminish: AoI falls from \(8.10\) slots at \(N=4\) to \(7.81\) slots at \(N=6\). MP-DQN achieves the lowest AoI for \(N\ge2\). The conventional reference remains unchanged because its array size is fixed at \(M=4\). We next vary the arrival probability in Fig.~\ref{fig:results}(c) using uniform weights $\omega_k=1/K$. We compute aggregate delivery ratio as $\mathrm{DR}_{\mathrm{agg}}(\lambda)=\sum_{K\in\{2,4,6\}}N_K^{\mathrm{del}}(\lambda)/\sum_{K\in\{2,4,6\}}N_K^{\mathrm{gen}}(\lambda)$, where $N_K^{\mathrm{del}}$ and $N_K^{\mathrm{gen}}$ count delivered and generated updates across all evaluation episodes for each $K$. Increasing $\lambda$ supplies fresher buffered updates, reducing AoI, whereas larger $K$ increases competition for TDMA service. The delivery ratio decreases from approximately $0.55$ to $0.09$, as TDMA access and energy budgets limit service while more generated updates are overwritten before delivery. 

The freshness advantage also holds across the per-device energy budgets in Fig.~\ref{fig:all2}(a). We evaluate each policy at its training budget without an episode-energy cap. The inset gives \(r_{\max}=\max_{k\in\mathcal K}(\widehat E_k/\bar E_k)\), where \(\widehat E_k\) is device \(k\)’s transmission energy averaged over all evaluated slots. Both schemes keep \(r_{\max}<1\) throughout, so every device’s measured average energy remains within its budget. At \(0.40\,\mu\mathrm{J/slot}\), the proposed scheme achieves \(8.63\) slots compared with \(20.51\) for Fixed-PASS, reducing AoI by \(57.9\%\). Joint scheduling and PA positioning allow the controller to improve the selected device’s channel while accounting for the shorter transmission interval caused by repositioning. It thus considers both update urgency and delivery-energy requirements when choosing which buffered update to send. We next examine how device priorities affect freshness in Fig.~\ref{fig:all2}(b), using \(K=5\), uniform weights \(\omega_k=1/K\), and graded weights \(\omega_k=2(K-k+1)/[K(K+1)]\). The bars report unweighted mean AoI per device. The proposed MP-DQN scheme achieves approximately \(8\)–\(9\) slots under uniform weights. With graded weights, device 1’s AoI decreases to approximately \(7\) slots, while device 5’s increases to \(13\) slots. Larger weights increase the penalty for stale updates, directing joint scheduling and PA reconfiguration toward higher-priority devices. The resulting AoI differences show how priority weights redistribute freshness among devices.

\vspace{3pt}
\section{Conclusion and Future Work}\label{sec:6}
We studied joint scheduling and PA reconfiguration to minimize long-term weighted AoI in a PASS-assisted uplink with mobile IoT devices under individual average-energy budgets. Computing the required transmit power analytically reduced the MP-DQN decisions to device selection and PA displacement. Position projection enforced PA feasibility, while device-specific penalties accounted for the energy budgets. The results showed lower AoI than Fixed-PASS, diminishing benefits from adding PAs, and freshness levels that reflected device priorities. Future work will jointly optimize pilot allocation and PA reconfiguration to reduce AoI when channel estimates are imperfect.
\bibliographystyle{IEEEtran}
\bibliography{references}

\end{document}